\documentclass[cameraready]{Interspeech}

\usepackage{iftex}
\usepackage{bbold}
\ifXeTeX\usepackage[T1]{fontenc}\fi  % local tectonic (XeTeX) build only: load the class's Times fonts; Overleaf (pdfLaTeX) is unaffected
\usepackage{multirow}
\usepackage{pgfplots}
\pgfplotsset{compat=1.18}
\usepgfplotslibrary{groupplots}
\usetikzlibrary{calc}
\definecolor{c1}{HTML}{1F5A96}
\definecolor{c2}{HTML}{3A8F3A}
\definecolor{c3}{HTML}{7FA8D1}
\definecolor{c4}{HTML}{C65D1E}
\definecolor{c5}{HTML}{E3A33B}
\title{Listen, Look Up, Learn: Towards Recursively Self-Improving\\ Automatic Speech Recognition}

\author[affiliation={1,2}]{Donghang}{Wu}
\author[affiliation={1}]{Yizhou}{Peng}
\author[affiliation={2}]{Aulia}{Adila}
\author[affiliation={2}]{Kunat}{Pipatanakul}
\author[affiliation={2}]{Anocha}{Sutaveephamochanon}
\author[affiliation={2}]{Yixian}{Tan}
\author[affiliation={2}]{Jonathan}{Heng}
\author[affiliation={1}]{Eng-Siong}{Chng}

\address{
    $^1$ Nanyang Technological University, Singapore \\
    $^2$ AI Singapore, Singapore
}

\email{donghang001@e.ntu.edu.sg, ASESChng@ntu.edu.sg}

\begin{document}

\maketitle

\begin{abstract}
An ideal speech recognizer should get better at listening by listening in the domain it serves. The key is to independently detect its own errors and learn to avoid repeating them in future transcriptions. To this end, we introduce RSI-ASR\footnote{\url{https://github.com/WuDH2000/rsi-asr}} to investigate whether an automatic speech recognition (ASR) model can achieve \textbf{recursive self-improvement (RSI)} from unlabelled speech without relying on external models for data filtering or training supervision. Specifically, RSI-ASR builds on the ability of an ASR model to recover words it initially misrecognized when given plausible alternatives. With candidates from a domain dictionary, the model re-decodes the original audio, replaces uncertain words with high-confidence corrections, and masks unresolved words in the training loss. The model trained on these refined pseudo-labels then detects and corrects errors in the next round. Experimental results show that RSI-ASR consistently improves recognition across four ASR models and two distinct domains. Without dictionary assistance at inference time, RSI-ASR reduces word error rate by 3.61--10.24 percentage points compared with the original models using dictionary-assisted decoding.

% Automatic speech recognition (ASR) models often struggle with vocabulary and speaking patterns specific to particular domains or users, while adapting them typically requires costly transcriptions. Humans, however, can learn unfamiliar words by noticing what they are unsure of, looking up possible matches, verifying them against what they heard, and remembering them for future encounters. Inspired by this process, we propose \textbf{RSI-ASR}\footnote{\url{https://github.com/WuDH2000/rsi-asr}}, a recursive self-improvement framework that enables ASR models to listen, look up, and learn from unlabelled speech, leveraging domain dictionaries for correction when available. In each iteration, the model itself identifies uncertain words, retrieves candidate corrections when a dictionary is available, verifies them and learns from selectively corrected pseudo-labels to improve its recognition of domain-specific vocabulary. The updated model continues this process in subsequent iterations, enabling recursive self-improvement without requiring an additional model for supervision or planning. Across two domains and four ASR models, RSI-ASR reduces word error rate by 3.61--10.24 percentage points compared with the original models using the same domain dictionary at inference time.


\end{abstract}

% =====================================================================================================

\section{Introduction}

\begin{figure*}[t]
  \centering
  \includegraphics[width=\textwidth]{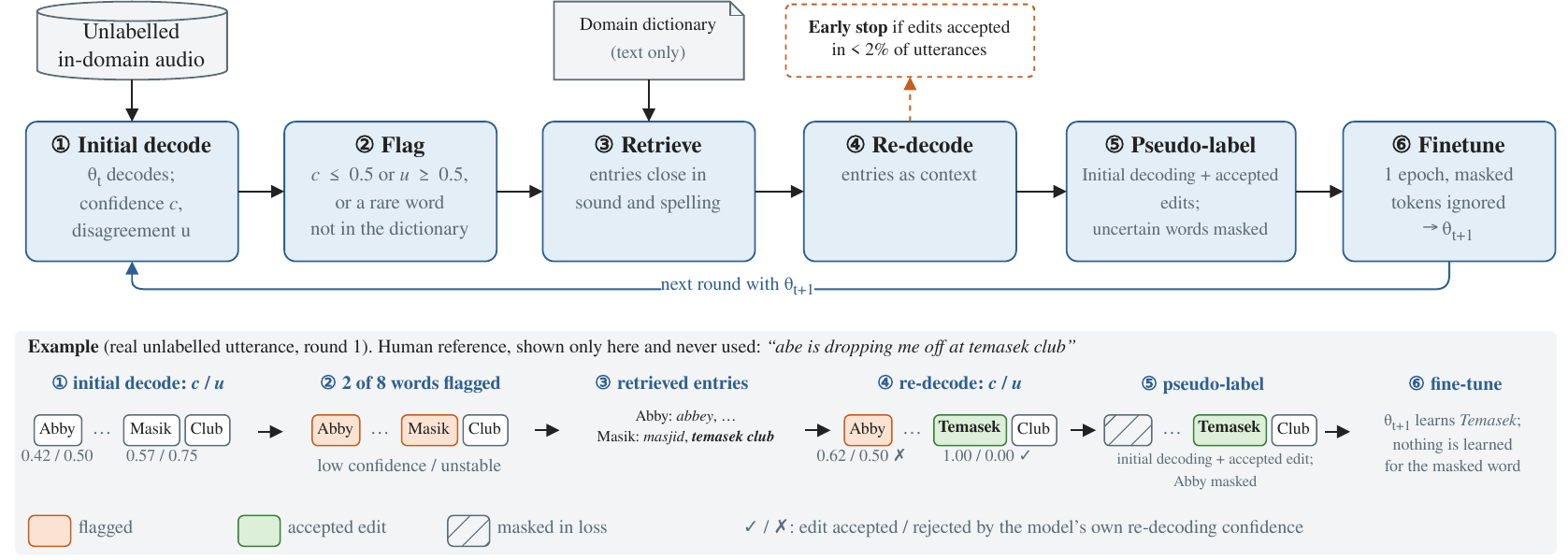}
  \caption{One round of dictionary-assisted recursive self-improvement. Top: the six steps on a subset of unlabelled speech. Bottom: the same steps on a real utterance in round~1. \emph{Masik} is replaced by \emph{Temasek} because the model is confident in \emph{Temasek} in the biased hypothesis; \emph{Abby} remains uncertain and is masked in the loss.}
  \label{fig:method}
\end{figure*}

Modern automatic speech recognition (ASR) models, such as Whisper~\cite{radford2023whisper} and Qwen3-ASR~\cite{shi2026qwen3asr}, achieve strong performance on general speech, yet their recognition accuracy may still be limited in specific domains or for individual users~\cite{lin2022suta}. 
Major sources of recognition errors include domain-specific vocabulary such as local place names, technical terminology, and aviation callsigns~\cite{peyser2020propernoun} and speaker-specific factors such as frequently used expressions. Such errors are particularly consequential because these words often carry essential information. Adapting ASR models to specific domains or individual users typically requires transcribed speech, which is costly to obtain, especially when accurate annotation demands specialized knowledge. In contrast, unlabelled speech from specific domains or users is often readily available.

Humans, however, can gradually adapt to unfamiliar speech environments without transcribed conversations. Consider a newcomer who hears an unfamiliar place name. They may notice their uncertainty, consult a map for possible matches, compare them with what they heard, and remember the name. When encountering the name again, they may recognize it without looking it up. As they become more familiar with the environment, what they have learned helps them interpret subsequent speech and continue learning, allowing their recognition to improve recursively. 
This inspires us to explore whether ASR models can similarly identify and correct their own recognition errors, learn from these corrections, and progressively improve their recognition without external supervision.

Realizing such self-improvement in ASR, however, is challenging because the model has no reference transcriptions to identify and correct its own errors. Existing self-training approaches learn from unlabelled speech using model-generated pseudo-labels~\cite{kahn2020selftraining,xu2020ipl,park2020noisystudent,likhomanenko2021slimipl}, often filtering unreliable predictions based on confidence estimates~\cite{khurana2021dust,hu2024star}. However, when a model consistently misrecognizes domain-specific words, its pseudo-labels may repeatedly contain the same errors. Training on these predictions can reinforce the mistakes, while filtering them cannot recover the correct words. A domain dictionary can provide candidate corrections, but it cannot determine which candidate, if any, matches the speech. To improve recursively, an ASR model must therefore go beyond learning from its existing predictions: it needs to obtain reliable corrections, learn from them, and use its improved capabilities to guide subsequent self-correction.

To address this challenge, we propose RSI-ASR, a recursive self-improvement framework that enables ASR models to improve from unlabelled speech without requiring additional models for supervision or planning. The ASR model itself identifies uncertain words, retrieves and verifies candidate corrections when a dictionary is available, and learns from selectively constructed pseudo-labels while masking unresolved uncertain words in the training loss. By learning from verified corrections, the model improves its recognition capabilities. Crucially, the improved model is itself responsible for identifying and verifying corrections in the following iteration, forming a recursive self-improvement loop.
We evaluate RSI-ASR on Singapore English and air traffic control speech using four ASR models. RSI-ASR consistently reduces word error rate (WER) by 3.61--10.24 percentage points compared with the original models using dictionary-assisted decoding, without requiring the dictionary at inference time.
Further experiments demonstrate its effectiveness in adapting to an individual speaker using less than two hours of unlabelled speech, as well as in adaptation without a domain dictionary.
Our main contributions are as follows:

\begin{itemize}
    \item We propose RSI-ASR, a recursive self-improvement framework that enables ASR models to identify, correct, and learn from their own recognition errors without paired transcription labels or additional supervisory models.

    \item We develop a self-correction and selective learning mechanism combining model-driven error identification, dictionary-based candidate retrieval, self-verification, and masked pseudo-label training, together with a label-free stopping criterion.

    \item We demonstrate consistent improvements across two domains and four ASR models, outperforming dictionary-assisted decoding, and analyze how learned corrections improve recognition across utterances. We further demonstrate the effectiveness of RSI-ASR in speaker-specific adaptation and adaptation without a dictionary.
\end{itemize}

% =====================================================================================================

\section{Related Work}

\subsection{Self-training and Unsupervised ASR Adaptation}

Self-training enables ASR models to adapt using unlabelled speech by treating their own predictions as pseudo-labels \cite{kahn2020selftraining,xu2020ipl,park2020noisystudent,likhomanenko2021slimipl}. To mitigate errors in pseudo-labels, uncertainty-driven approaches such as DUST~\cite{khurana2021dust} assess prediction consistency, while STAR~\cite{hu2024star} estimates token-level pseudo-label quality from decoding information. Unsupervised self-training has also been explored for speaker personalization through consistency-based learning~\cite{zhang2024personalisation}. Although these approaches enable adaptation without reference transcriptions, their learning signals primarily rely on the model's existing predictions rather than explicit corrections to misrecognized words.

\subsection{Recursive Self-Improvement for Audio Models}

Recent work has explored recursive self-improvement in audio language models. EvoAudio~\cite{wang2026evoaudio} uses an external LLM to plan subsequent training rounds and constructs verifiable training tasks for model improvement. AudioRSI~\cite{fan2026audiorsi} instead employs a periodically updated critic derived from the audio model itself to evaluate reasoning trajectories. In contrast, RSI-ASR requires neither an external planning model nor a separately maintained critic. The ASR model itself identifies potential recognition errors, verifies candidate corrections, and learns from them. The updated model then repeats this process, forming a recursive self-improvement loop without additional supervisory models.

\section{Method}
\label{sec:method}

\subsection{Problem formulation}
We consider adapting a pretrained ASR model $\theta_0$ to a target domain or speaker using an unlabelled speech pool $\mathcal{U}$. When available, a text-only domain dictionary $\mathcal{D}$ provides candidate corrections for uncertain predictions. The dictionary contains entries of one to three words, such as place names or technical terms, but provides no transcriptions paired with $\mathcal{U}$. Our objective is to improve recognition without paired transcription labels by enabling the ASR model to identify potential errors, evaluate candidate corrections, and learn from corrections to its own predictions.

RSI-ASR proceeds through successive model updates. In round $t$, the current model $\theta_t$ processes a sampled subset $\mathcal{S}_t \subset \mathcal{U}$ and identifies potential recognition errors. When a dictionary $\mathcal{D}$ is available, the model retrieves and evaluates candidate corrections. The model is then fine-tuned on selectively constructed pseudo-labels to obtain $\theta_{t+1}$, which performs the next round of self-improvement. Each round comprises three stages: \emph{Listen}, \emph{Look Up} (when a dictionary is available), and \emph{Learn}.

\subsection{Listen: locating potential recognition errors}

For each utterance $x\in\mathcal{S}_t$, the model $\theta_t$ first performs greedy decoding without dictionary context, producing an initial token sequence $\boldsymbol{\hat{y}}$ and its corresponding word sequence $\hat{\boldsymbol{w}}=(w_1,\ldots,w_n)$. We use two word-level signals to identify potentially misrecognized words: confidence and sampling disagreement.

For each word $w_i$, we define its confidence as the minimum probability among its constituent tokens:
\begin{equation}
  c(w_i)=\min_{k\in T(w_i)}
  p_{\theta_t}(\hat{y}_k\mid\hat{y}_{<k},x),
\end{equation}
where $T(w_i)$ denotes the token positions corresponding to $w_i$.

To measure disagreement, we sample $K=4$ additional hypotheses and align their word sequences with $\hat{\boldsymbol{w}}$ using word-level edit distance. The disagreement of each word $w_i$ is defined as the fraction of sampled hypotheses in which the aligned word differs from $w_i$:
\begin{equation}
  u(w_i)=\frac{1}{K}\sum_{j=1}^{K}
  \mathbb{1}[\hat{w}_i^{(j)}\neq w_i],
\end{equation}
where $\mathbb{1}[\cdot]$ is the indicator function, which equals $1$ if the condition is true and $0$ otherwise, $\hat{w}_i^{(j)}$ denotes the word aligned with $w_i$ in the $j$-th sampled hypothesis, including missing words as mismatches.

We combine confidence and disagreement into a word-level uncertainty score:
\begin{equation}
  s(w_i)=\max\left(
  \frac{1-c(w_i)}{0.5},\,
  \frac{u(w_i)}{0.5}
  \right),
  \label{eq:s}
\end{equation}
and flag words with $s(w_i)\ge 1$. 
Since confidence and disagreement may fail to detect consistent, high-confidence errors, we introduce an additional heuristic based on word frequency. 
Specifically, 
we also flag words that are rare in general English and not in the dictionary if it is available, measured by a wordfreq Zipf score below 3~\cite{speer2022wordfreq}. We only consider words containing at least three letters.

\subsection{Look Up: correction and self-verification}
The Listen stage identifies potentially incorrect words but does not determine their correct transcriptions. When a domain dictionary $\mathcal{D}$ is available, we retrieve candidate corrections and use the ASR model itself to evaluate them through re-decoding the audio.

\textbf{Candidate retrieval.}
For each flagged word $w_i$, we consider all sequences of one to three consecutive words in $\hat{\boldsymbol{w}}$ that contain $w_i$. This accounts for cases where a single domain-specific word is misrecognized as multiple words, such as \emph{cars rule} instead of \emph{Karlsruhe}. 
For each sequence $v$ and dictionary entry $e$, we compute phoneme similarity $r_{\mathrm{phon}}(e,v)$ and spelling similarity $r_{\mathrm{spell}}(e,v)$ using normalized edit similarity. Pronunciation is compared using phoneme sequences generated by eSpeak~\cite{bernard2021phonemizer}. We define the overall similarity as
\begin{equation}
  \mathrm{sim}(e,v)=\min\left(
  r_{\mathrm{phon}}(e,v),
  r_{\mathrm{spell}}(e,v)
  \right).
\end{equation}
We then rank the entries by $\mathrm{sim}(e,v)$ and select the top eight per flagged word, with at most 15 per utterance.

\textbf{Re-decoding.}
The retrieved candidates are provided as context to the ASR model, which decodes the same audio again to produce a new token sequence $\hat{\boldsymbol{y}}^{\mathrm b}$ and its corresponding word sequence $\hat{\boldsymbol{w}}^{\mathrm b}$. We calculate the uncertainty score $s(w^{\mathrm b}_i)$ for each word $w^{\mathrm b}_i$ using the same method as in the Listen stage.

\textbf{Self-verification.}
We compare the original word sequence $\hat{\boldsymbol{w}}$ with the re-decoded sequence $\hat{\boldsymbol{w}}^{\mathrm b}$ to identify the modified parts. Each modification may involve multiple words (e.g., \emph{cars rule} to \emph{Karlsruhe}). Let $W$ and $W'$ denote the corresponding word spans before and after the modification, respectively. We accept a correction only if at least half of the words in $W$ were flagged in the Listen stage and all words in $W'$ have uncertainty scores below $1$:
\begin{equation}
  \frac{n_{\mathrm{flagged}}(W)}{|W|}\geq\frac{1}{2},
  \qquad
  \max_{w'\in W'}s(w')<1,
  \label{eq:accept}
\end{equation}
where $n_{\mathrm{flagged}}(W)$ is the number of flagged words in $W$. The accepted corrections are then used to construct the pseudo-labels for the Learn stage.

\subsection{Learn: selective training on corrected pseudo-labels}

We construct the pseudo-label $\tilde{\boldsymbol{y}}$
by applying any accepted corrections to the initial
hypothesis $\hat{\boldsymbol{y}}$. To avoid learning from uncertain predictions, we introduce a binary loss mask $m_k(x)$, which is set to $0$ for tokens corresponding to flagged but uncorrected words and $1$ otherwise. We fine-tune the model for one epoch using the masked cross-entropy loss:
\begin{equation}
  \mathcal{L}(\theta) =
  -\sum_{x\in\mathcal{S}_t}\sum_k
  m_k(x)\log p_\theta(\tilde{y}_k\mid\tilde{y}_{<k},x).
\end{equation}

Training is performed without dictionary context, allowing the model to learn the corrections directly from the audio.

\subsection{Recursion and label-free stopping}

After each round of fine-tuning, the updated model $\theta_{t+1}$ can benefit from corrections learned in previous utterances when recognizing new speech. More importantly, $\theta_{t+1}$ continues to identify uncertain words and construct pseudo-labels, while dictionary-assisted correction, when available, provides additional supervision. 
Thus, improvements in the model's recognition capabilities can lead to more reliable supervision in subsequent rounds, enabling recursive self-improvement.

As the model learns from corrections, fewer words may require dictionary-assisted correction. 
To determine when to stop without reference transcriptions, we define $\rho_t$ as the fraction of utterances in the sampled subset $\mathcal{S}_t$ in round $t$ with at least one accepted correction. A low $\rho_t$ indicates that the model obtains little additional corrective supervision from the dictionary. We stop before fine-tuning when $\rho_t<2\%$, or after a maximum of 15 rounds. 
If a dictionary is not available, we train for 15 rounds using uncertainty masking alone, without candidate retrieval or correction.

% =====================================================================================================
\section{Experiments}

\subsection{Setup}

\textbf{Domains.} We evaluate the framework on two domains. \emph{Singapore English}: read speech from Part~2 of the National Speech Corpus (NSC)~\cite{koh2019nsc}, whose prompts are dense in local names (2.32M utterances, 727 speakers), and the test set is the official Part-2 test set (1,000 utterances). The dictionary contains the 1--3-word n-grams occurring at least three times in 150k held-out training transcripts of the same corpus (51,262 entries), i.e.\ in-domain text that is not paired with the pool audio. \emph{Air traffic control}: controller speech in real-time simulations (ATCOSIM)~\cite{hofbauer2008atcosim}, with the standard split. The training audio consists of 7,603 utterances of 8.4\,h and the test set has 1,892 utterances. The dictionary is built from public registries: airline names and callsigns from OpenFlights~\cite{openflights}, airport, city and navigation-aid names from OurAirports~\cite{ourairports}, and the ICAO spelling alphabet (85,526 entries).

\textbf{Models and training.} We apply an identical recipe to four public models: Qwen3-ASR-1.7B and -0.6B~\cite{shi2026qwen3asr}, Polyglot-Lion-1.7B~\cite{dang2026polyglotlion}, and Whisper-large-v3~\cite{radford2023whisper}. 
For the main experiments, each round samples 100k utterances from NSC or 7k from ATCOSIM. The learning rate is set as $2\times10^{-5}$ and the batch size is 32. All thresholds of Section~\ref{sec:method} are shared by both domains and all models.

\textbf{Evaluation.} We report WER after lower-casing, removing punctuation and writing numbers as digits, one per token. We compare with the \emph{original} model and with the original model \emph{+ dictionary}, i.e.\ with the flagging, retrieval, re-decoding and self-verification of Section~\ref{sec:method} applied at test time. Significance is assessed with a paired bootstrap over utterances (95\% confidence intervals).

\begin{table}[t]
  \caption{Test WER (\%). RSI-ASR: the model at the round selected by the stopping rule, decoded without the dictionary; + dict.: the dictionary applied at test time as in Section~\ref{sec:method}. $\Delta$: 95\% paired bootstrap confidence interval of the relative WER change of RSI-ASR w.r.t.\ original + dictionary.}
  \label{tab:main}
  \centering
  \footnotesize
  \setlength{\tabcolsep}{3pt}
  \resizebox{\columnwidth}{!}{\begin{tabular}{@{}llccccr@{}}
    \toprule
    & & & Original & & RSI-ASR & \\
    & Model & Original & + dict. & RSI-ASR & + dict. & $\Delta$ (\%) \\
    \midrule
    \multirow{4}{*}{\rotatebox{90}{NSC}}
    & Qwen3-ASR-1.7B     & 22.53 & 19.14 & 13.99 & \textbf{13.86} & [$-30.97$, $-22.55$] \\
    & Qwen3-ASR-0.6B     & 27.25 & 24.18 & 18.42 & \textbf{17.94} & [$-27.11$, $-20.44$] \\
    & Polyglot-Lion-1.7B & 24.44 & 21.99 & 16.69 & \textbf{16.45} & [$-27.64$, $-20.43$] \\
    & Whisper-large-v3   & 28.54 & 25.61 & 17.54 & \textbf{17.06} & [$-35.27$, $-27.62$] \\
    \midrule
    \multirow{4}{*}{\rotatebox{90}{ATCOSIM}}
    & Qwen3-ASR-1.7B     & 23.04 & 22.31 & \textbf{18.70} & 19.04 & [$-18.55$, $-13.70$] \\
    & Qwen3-ASR-0.6B     & 32.06 & 31.55 & \textbf{24.66} & 25.19 & [$-23.91$, $-19.74$] \\
    & Polyglot-Lion-1.7B & 29.68 & 29.57 & 19.33 & \textbf{19.30} & [$-38.09$, $-31.75$] \\
    & Whisper-large-v3   & 21.44 & 20.44 & \textbf{13.42} & 13.95 & [$-37.07$, $-31.70$] \\
    \bottomrule
  \end{tabular}}
\end{table}

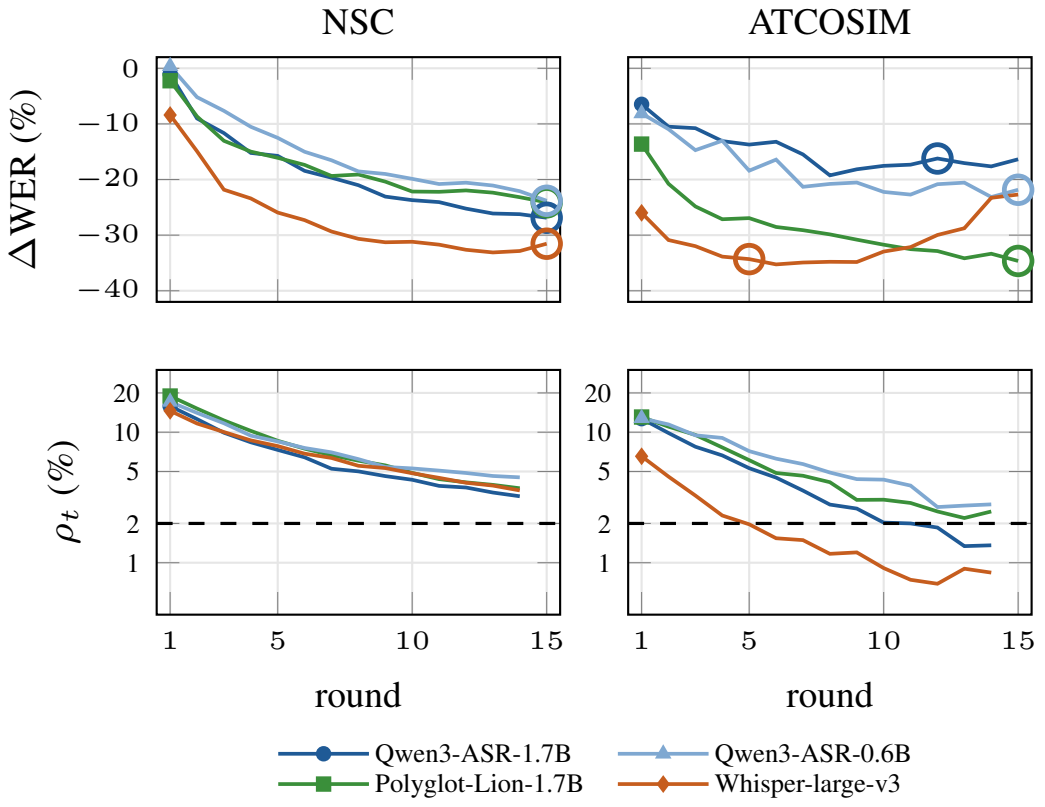
\begin{figure}[t]
  \centering
  \pgfplotsset{every axis/.append style={width=4.25cm, height=3.2cm, font=\scriptsize, xmin=0.5, xmax=15.5, xtick={1,5,10,15},
  tick label style={font=\tiny}, label style={font=\scriptsize}, title style={font=\scriptsize, yshift=-1.2ex},
  every axis plot/.append style={line width=0.7pt, mark size=1.1pt}, grid=major, grid style={gray!20}}}
\begin{tikzpicture}
\begin{groupplot}[group style={group size=2 by 2, horizontal sep=0.45cm, vertical sep=0.45cm, xlabels at=edge bottom, xticklabels at=edge bottom, yticklabels at=edge left}, xlabel={round}]
\nextgroupplot[title={NSC}, ymin=-42, ymax=2, ylabel={$\Delta$WER (\%)}]
\addplot[c1, mark=*, mark repeat=20] coordinates {(1,-1.05) (2,-9.02) (3,-11.65) (4,-15.22) (5,-15.75) (6,-18.44) (7,-19.67) (8,-21.02) (9,-23.07) (10,-23.71) (11,-24.06) (12,-25.23) (13,-26.11) (14,-26.23) (15,-26.87)};\label{l1}
\addplot[c1, only marks, mark=o, mark size=2.6pt, line width=0.9pt, forget plot] coordinates {(15,-26.87)};
\addplot[c2, mark=square*, mark repeat=20] coordinates {(1,-2.24) (2,-8.66) (3,-13.04) (4,-14.98) (5,-16.10) (6,-17.37) (7,-19.36) (8,-19.10) (9,-20.38) (10,-22.16) (11,-22.21) (12,-21.96) (13,-22.36) (14,-23.18) (15,-24.10)};\label{l2}
\addplot[c2, only marks, mark=o, mark size=2.6pt, line width=0.9pt, forget plot] coordinates {(15,-24.10)};
\addplot[c3, mark=triangle*, mark repeat=20] coordinates {(1,0.37) (2,-5.19) (3,-7.65) (4,-10.52) (5,-12.51) (6,-15.01) (7,-16.54) (8,-18.54) (9,-19.00) (10,-19.88) (11,-20.81) (12,-20.57) (13,-21.08) (14,-22.10) (15,-23.82)};\label{l3}
\addplot[c3, only marks, mark=o, mark size=2.6pt, line width=0.9pt, forget plot] coordinates {(15,-23.82)};
\addplot[c4, mark=diamond*, mark repeat=20] coordinates {(1,-8.40) (2,-14.92) (3,-21.83) (4,-23.40) (5,-25.94) (6,-27.30) (7,-29.35) (8,-30.66) (9,-31.28) (10,-31.19) (11,-31.71) (12,-32.63) (13,-33.11) (14,-32.85) (15,-31.54)};\label{l4}
\addplot[c4, only marks, mark=o, mark size=2.6pt, line width=0.9pt, forget plot] coordinates {(15,-31.54)};
\nextgroupplot[title={ATCOSIM}, ymin=-42, ymax=2]
\addplot[c1, mark=*, mark repeat=20] coordinates {(1,-6.48) (2,-10.50) (3,-10.77) (4,-13.09) (5,-13.72) (6,-13.21) (7,-15.49) (8,-19.25) (9,-18.16) (10,-17.54) (11,-17.33) (12,-16.22) (13,-17.05) (14,-17.64) (15,-16.36)};\label{l5}
\addplot[c1, only marks, mark=o, mark size=2.6pt, line width=0.9pt, forget plot] coordinates {(12,-16.22)};
\addplot[c2, mark=square*, mark repeat=20] coordinates {(1,-13.63) (2,-20.77) (3,-24.84) (4,-27.14) (5,-26.94) (6,-28.53) (7,-29.11) (8,-29.86) (9,-30.81) (10,-31.72) (11,-32.52) (12,-32.86) (13,-34.16) (14,-33.34) (15,-34.64)};
\addplot[c2, only marks, mark=o, mark size=2.6pt, line width=0.9pt, forget plot] coordinates {(15,-34.64)};
\addplot[c3, mark=triangle*, mark repeat=20] coordinates {(1,-8.12) (2,-10.95) (3,-14.72) (4,-13.03) (5,-18.41) (6,-16.42) (7,-21.31) (8,-20.79) (9,-20.54) (10,-22.23) (11,-22.71) (12,-20.84) (13,-20.56) (14,-23.15) (15,-21.84)};
\addplot[c3, only marks, mark=o, mark size=2.6pt, line width=0.9pt, forget plot] coordinates {(15,-21.84)};
\addplot[c4, mark=diamond*, mark repeat=20] coordinates {(1,-25.99) (2,-30.88) (3,-31.98) (4,-33.86) (5,-34.31) (6,-35.26) (7,-34.92) (8,-34.79) (9,-34.83) (10,-32.95) (11,-32.15) (12,-29.97) (13,-28.76) (14,-23.29) (15,-22.70)};
\addplot[c4, only marks, mark=o, mark size=2.6pt, line width=0.9pt, forget plot] coordinates {(5,-34.31)};
\nextgroupplot[ymode=log, ymin=0.4, ymax=30, ytick={1,2,5,10,20}, yticklabels={1,2,5,10,20}, ylabel={$\rho_t$ (\%)}]
\addplot[c1, mark=*, mark repeat=20, forget plot] coordinates {(1,15.84) (2,12.60) (3,9.91) (4,8.37) (5,7.32) (6,6.42) (7,5.25) (8,5.01) (9,4.61) (10,4.32) (11,3.88) (12,3.77) (13,3.45) (14,3.23)};
\addplot[c2, mark=square*, mark repeat=20, forget plot] coordinates {(1,18.93) (2,15.18) (3,12.31) (4,10.24) (5,8.60) (6,7.48) (7,6.66) (8,6.05) (9,5.57) (10,4.88) (11,4.37) (12,4.13) (13,3.95) (14,3.72)};
\addplot[c3, mark=triangle*, mark repeat=20, forget plot] coordinates {(1,17.06) (2,14.06) (3,11.71) (4,9.41) (5,8.50) (6,7.57) (7,7.01) (8,6.22) (9,5.42) (10,5.28) (11,5.08) (12,4.87) (13,4.62) (14,4.51)};
\addplot[c4, mark=diamond*, mark repeat=20, forget plot] coordinates {(1,14.58) (2,11.66) (3,10.03) (4,8.66) (5,7.83) (6,6.85) (7,6.35) (8,5.53) (9,5.31) (10,4.85) (11,4.47) (12,4.10) (13,3.90) (14,3.58)};
\addplot[black, dashed, line width=0.6pt, forget plot, domain=0.5:15.5] {2};
\nextgroupplot[ymode=log, ymin=0.4, ymax=30, ytick={1,2,5,10,20}, yticklabels={1,2,5,10,20}]
\addplot[c1, mark=*, mark repeat=20, forget plot] coordinates {(1,12.70) (2,9.86) (3,7.74) (4,6.64) (5,5.30) (6,4.49) (7,3.57) (8,2.79) (9,2.60) (10,2.03) (11,2.00) (12,1.86) (13,1.34) (14,1.36)};
\addplot[c2, mark=square*, mark repeat=20, forget plot] coordinates {(1,13.07) (2,11.03) (3,9.53) (4,7.64) (5,6.11) (6,4.87) (7,4.64) (8,4.14) (9,3.03) (10,3.04) (11,2.87) (12,2.47) (13,2.20) (14,2.47)};
\addplot[c3, mark=triangle*, mark repeat=20, forget plot] coordinates {(1,12.79) (2,11.47) (3,9.47) (4,9.04) (5,7.16) (6,6.27) (7,5.70) (8,4.91) (9,4.37) (10,4.33) (11,3.90) (12,2.67) (13,2.74) (14,2.80)};
\addplot[c4, mark=diamond*, mark repeat=20, forget plot] coordinates {(1,6.54) (2,4.57) (3,3.27) (4,2.30) (5,1.97) (6,1.54) (7,1.49) (8,1.17) (9,1.20) (10,0.91) (11,0.74) (12,0.69) (13,0.90) (14,0.84)};
\addplot[black, dashed, line width=0.6pt, forget plot, domain=0.5:15.5] {2};
\end{groupplot}
\node[anchor=north] at ($(group c1r2.south)!0.5!(group c2r2.south)+(0,-0.72cm)$) {\tiny
 \setlength{\tabcolsep}{3pt}\begin{tabular}{@{}ll@{}}\ref*{l1}\,Qwen3-ASR-1.7B & \ref*{l3}\,Qwen3-ASR-0.6B\\ \ref*{l2}\,Polyglot-Lion-1.7B & \ref*{l4}\,Whisper-large-v3\end{tabular}};
\end{tikzpicture}
  \caption{Top: test WER per round relative to original + dict (lower is better); circles mark the round selected by the stopping rule. Bottom: $\rho_t$ per round. Dashed line: 2\% threshold.}
  \label{fig:curves}
\end{figure}

\subsection{Main results}

Table~\ref{tab:main} shows that RSI-ASR consistently reduces WER across all four ASR models on both domains. Compared with the original models using dictionary-assisted decoding, RSI-ASR reduces WER by 5.15--8.07 percentage points on NSC and 3.61--10.24 percentage points on ATCOSIM, without requiring the dictionary at test time. All improvements are statistically significant, with 95\% paired bootstrap confidence intervals excluding zero. Furthermore, applying the dictionary to RSI-ASR changes WER by at most 0.53 percentage points, indicating that the model has acquired domain-specific recognition capabilities through training.

Fig.~\ref{fig:curves} illustrates how RSI-ASR improves over successive iterations. On NSC, WER decreases almost monotonically over 15 rounds, while the accepted correction rate $\rho_t$ gradually declines but remains above 3\%. On ATCOSIM, WER tends to stabilize earlier as $\rho_t$ decreases more rapidly, with two models reaching the 2\% stopping threshold. 
This difference is likely due to the much smaller unlabelled speech pool in ATCOSIM (7,603 utterances versus 2.32M in NSC), where successive rounds repeatedly process nearly the same utterances.
For Whisper-large-v3, WER increases after round 6 despite continued improvements in domain-word recognition. We notice that the model begins formatting radio frequencies as numbers such as ``134.52'' even when ``decimal'' was not spoken. The stopping criterion selects round 5 for this model, before the degradation occurs. 
Across all eight runs, the selected rounds achieve an average relative WER increase of only 1.2\% over the best-performing rounds, compared with 3.4\% for the final rounds.

\begin{table}[t]
  \caption{Test WER (\%) on ATCOSIM speaker \texttt{sm2}, using 1.79 h of unlabelled speech for adaptation. + dict.: the dictionary applied at test time as in Section~\ref{sec:method}.}
  \label{tab:single_speaker}
  \centering
  \footnotesize
  \setlength{\tabcolsep}{3pt}
  \resizebox{\columnwidth}{!}{\begin{tabular}{@{}lcccc@{}}
    \toprule
    & & Original & & RSI-ASR \\
    Model & Original & + dict. & RSI-ASR & + dict. \\
    \midrule
    Qwen3-ASR-1.7B   & 21.84 & 21.47 & 14.67 & \textbf{14.45} \\
    Whisper-large-v3 & 15.20 & 15.89 & \textbf{11.80} & 13.12 \\
    \bottomrule
  \end{tabular}}
\end{table}

\subsection{Analysis}

\begin{table}[t]
  \caption{Domain-word errors of the original model on the test set, and the number corrected by the original model + dictionary (a) and by RSI-ASR without the dictionary (b). (b)$\setminus$(a): corrected by (b) but not by (a). Introduced: originally correct, wrong after RSI-ASR.}
  \label{tab:transfer}
  \centering
  \scriptsize
  \setlength{\tabcolsep}{3.6pt}
  \resizebox{\columnwidth}{!}{\begin{tabular}{@{}llrrrrr@{}}
    \toprule
    & & & \multicolumn{3}{c}{Corrected by} & \\
    \cmidrule(lr){4-6}
    & Model & Errors & (a) orig.\,+\,dict. & (b) RSI-ASR & (b)$\setminus$(a) & Introduced \\
    \midrule
    \multirow{4}{*}{NSC} & Qwen3-1.7B    & 1,201 & 240 & 496 & 313 & 44 \\
                         & Qwen3-0.6B    & 1,472 & 202 & 537 & 394 & 49 \\
                         & Polyglot-1.7B & 1,321 & 196 & 505 & 356 & 51 \\
                         & Whisper-L     & 1,342 & 207 & 537 & 381 & 68 \\
    \midrule
    \multirow{4}{*}{ATC} & Qwen3-1.7B    & 1,052 &  63 & 221 & 184 & 41 \\
                         & Qwen3-0.6B    & 1,261 &  36 & 277 & 248 & 43 \\
                         & Polyglot-1.7B & 1,195 &  62 & 250 & 208 & 29 \\
                         & Whisper-L     &   918 &  28 & 339 & 314 & 37 \\
    \bottomrule
  \end{tabular}}
\end{table}

\textbf{Why RSI-ASR outperforms the original model + dictionary.}
The original model + dictionary uses the same correction procedure as the first round of RSI-ASR, but does not learn from the corrections. For this analysis, we define domain words as reference words that appear in the domain dictionary and have a general-English Zipf frequency below $3.5$~\cite{speer2022wordfreq}.
Table~\ref{tab:transfer} shows that RSI-ASR corrects 2.1--12.1 times as many of the original model's domain-word errors as the model with dictionary assistance. In each setting, RSI-ASR corrects 184--394 errors that the original model with dictionary assistance fails to correct.
This improvement comes from two complementary effects. First, corrections learned from some utterances can improve the recognition of the same domain words in other utterances, allowing the model to generalize beyond the corrected examples. Second, the updated model performs error detection and correction in subsequent rounds, obtaining further corrections and learning from them. Through this recursive process, the improvements accumulate across iterations. Moreover, RSI-ASR introduces far fewer new domain-word errors than it corrects.

\textbf{Speaker-specific adaptation.}
We further evaluate RSI-ASR on a single speaker (\texttt{sm2}) from ATCOSIM. The unlabelled adaptation pool contains 1,588 utterances (1.79 h), while the test set contains 202 utterances (0.20 h). We use the entire adaptation pool in each round without reference transcriptions. As shown in Table~\ref{tab:single_speaker}, RSI-ASR reduces WER from 21.84\% to 14.67\% for Qwen3-ASR-1.7B and from 15.20\% to 11.80\% for Whisper-large-v3. These results demonstrate that RSI-ASR can adapt general-purpose ASR models to an individual speaker using less than two hours of unlabelled speech, without requiring speaker-specific transcriptions.

\textbf{Adaptation without a dictionary.}
To examine whether ASR models can improve without a domain dictionary, we evaluate a variant that only uses uncertainty masking without candidate retrieval or correction. On NSC, this variant reduces WER from 22.53\% to 19.85\% for Qwen3-ASR-1.7B and from 28.54\% to 26.29\% for Whisper-large-v3. On ATCOSIM, WER decreases from 23.04\% to 19.64\% and from 21.44\% to 15.85\%, respectively. With dicionary, RSI-ASR further reduces WER to 13.99\% and 17.54\% on NSC, and 18.70\% and 13.42\% on ATCOSIM. These results show that uncertainty-based selective training can improve ASR without a dictionary, while dictionary-assisted correction enables further improvements.

\begin{table}[t]
\caption{
WER (\%) on four general English test sets and NSC.
LS-clean/LS-other: LibriSpeech test-clean/test-other;
CV17: Common Voice 17;
$\Delta$WER (\%): mean relative WER change across the four general English test sets compared with the original model.
Interp.: equal-weight interpolation between the original and RSI-ASR models.
}

  \label{tab:forget}
  \centering
  \scriptsize
  \setlength{\tabcolsep}{3.2pt}
  \resizebox{\columnwidth}{!}{\begin{tabular}{@{}llrrrrrr@{}}
    \toprule
    Model & System & LS-clean & LS-other & CV17 & VoxPopuli & $\Delta$WER (\%) & NSC \\
    \midrule
    \multirow{3}{*}{Qwen3-1.7B} & Original & 1.61 & 3.42 & 9.07 & 6.32 &        & 22.53 \\
                                & RSI-ASR  & 2.53 & 6.02 & 13.96 & 9.70 & $+60$\% & 13.99 \\
                                & Interp.  & 1.83 & 4.12 & 10.46 & 8.25 & $+20$\% & 15.18 \\
    \midrule
    \multirow{3}{*}{Qwen3-0.6B} & Original & 2.14 & 4.49 & 11.71 & 7.56 &        & 27.25 \\
                                & RSI-ASR  & 4.09 & 9.45 & 18.79 & 11.23 & $+78$\% & 18.42 \\
                                & Interp.  & 2.61 & 5.83 & 13.60 & 9.05 & $+22$\% & 19.54 \\
    \midrule
    \multirow{3}{*}{Polyglot-1.7B} & Original & 1.96 & 4.25 & 15.65 & 8.32 &        & 24.44 \\
                                   & RSI-ASR  & 2.92 & 6.56 & 14.91 & 10.54 & $+31$\% & 16.69 \\
                                   & Interp.  & 2.07 & 4.49 & 11.89 & 9.85 & $+1$\% & 18.11 \\
    \midrule
    \multirow{3}{*}{Whisper-L} & Original & 1.93 & 3.93 & 11.85 & 10.03 &        & 28.54 \\
                               & RSI-ASR  & 3.27 & 6.68 & 16.45 & 9.64 & $+44$\% & 17.54 \\
                               & Interp.  & 2.05 & 4.32 & 12.27 & 8.52 & $+1$\% & 19.79 \\
    \bottomrule
  \end{tabular}}
\end{table}

\textbf{Forgetting of general English.}
To evaluate general-domain forgetting, we test the models adapted to NSC on four general English test sets: LibriSpeech test-clean and test-other \cite{librispeech}, Common Voice 17 \cite{commonvoice}, and VoxPopuli \cite{voxpopuli}. As shown in Table~\ref{tab:forget}, RSI-ASR increases WER on these test sets, with a mean relative increase of 31--78\% across models. We mitigate this degradation by averaging the weights of the original and RSI-ASR models, without additional training. This reduces the mean relative WER increase to 1--22\%, while retaining the relative WER reduction on NSC compared with the original models using the dictionary.

\section{Discussion}

\textbf{When is recursive self-improvement possible?}
The opportunity for RSI arises when an ASR model can exploit its existing capabilities to generate supervision that improves its own recognition. Even without external lexical knowledge, the model can assess the reliability of its predictions and selectively learn from them. Our experiments without a dictionary demonstrate that this alone can reduce WER by 2.25--5.59 percentage points. However, selective learning primarily exploits reliable predictions that the model can already produce, limiting its ability to overcome systematic recognition errors.

A dictionary further expands the opportunity for self-improvement by exposing a gap between what the model can recognize independently and what it can recognize when provided with plausible alternatives. Exploiting this gap depends on the detectability of recognition errors, the availability of correct alternatives, and the model's ability to verify them against the speech. The magnitude of improvement further depends on how well the learned corrections generalize across utterances. Domains with frequently occurring misrecognized words are particularly favorable, since learning from a few corrected occurrences may improve the recognition of many others. Crucially, when improvements in recognition enable the model to generate more reliable or previously inaccessible supervision, a positive feedback loop emerges between recognition and supervision generation, enabling recursive rather than one-off self-improvement.

\textbf{What limits recursive self-improvement?}
The initial performance of an ASR model under additional guidance does not necessarily determine the upper limit of its self-improvement. On ATCOSIM, for example, dictionary-assisted decoding reduces the WER of the original Polyglot-Lion-1.7B by only 0.11 percentage points, whereas RSI-ASR achieves a reduction of 10.35 percentage points without dictionary assistance at test time. The benefits of learning from corrective supervision can therefore substantially exceed the immediate benefits of applying corrections at inference time.

More generally, the limit of RSI depends on whether the current model can continue to generate supervision that leads to further improvements. As the model improves, its remaining errors may become increasingly difficult to detect, correct, or learn from. Without a dictionary, systematic errors that the model repeatedly predicts with high confidence may persist. With a dictionary, additional bottlenecks arise when correct alternatives cannot be retrieved or reliably verified. Consequently, the effective limit of RSI is jointly determined by the model's capabilities, the available data and external knowledge, and the mechanism through which supervision is generated and learned.

A declining correction acceptance rate reflects diminishing corrective supervision under the current mechanism. Our stopping criterion thus characterizes the exhaustion of available correction opportunities rather than the intrinsic recognition limit of the ASR model.

As shown in Table~\ref{tab:main}, applying dictionary assistance to the final RSI-ASR models changes WER by at most 0.53 percentage points, suggesting that the additional benefits of the current correction mechanism have largely diminished. This highlights a central challenge for RSI: extending its ability to generate useful supervision as the model improves, rather than merely increasing the number of learning iterations.

% =====================================================================================================

\section{Conclusion}
We presented RSI-ASR, a recursive self-improvement framework for adapting ASR models using unlabelled speech. The model identifies potential recognition errors, evaluates candidate corrections when a dictionary is available, and learns from selectively constructed pseudo-labels while masking unresolved uncertain words. The updated model continues this process, allowing recognition improvements to accumulate across iterations. 
Experiments on two domains and four ASR models show that RSI-ASR reduces WER by 3.61--10.24 percentage points compared with the original models using dictionary-assisted decoding, without requiring the dictionary at inference time. Additional experiments demonstrate effective adaptation to an individual speaker using less than two hours of unlabelled speech, while uncertainty-based selective training also improves recognition without a dictionary.

% =====================================================================================================
% \section{Generative AI Use Disclosure}
% Generative AI tools were used to assist with the drafting and editing of this manuscript. All authors reviewed and take full responsibility for the content.

\bibliographystyle{IEEEtran}
\bibliography{refs}

@inproceedings{radford2023whisper,
  title={Robust speech recognition via large-scale weak supervision},
  author={Radford, Alec and Kim, Jong Wook and Xu, Tao and Brockman, Greg and McLeavey, Christine and Sutskever, Ilya},
  booktitle={International conference on machine learning},
  pages={28492--28518},
  year={2023},
  organization={PMLR}
}

@article{shi2026qwen3asr,
  title={{Qwen3-ASR} Technical Report},
  author={Shi, Xian and Wang, Xiong and Guo, Zhifang and Wang, Yongqi and Zhang, Pei and Zhang, Xinyu and Guo, Zishan and Hao, Hongkun and Xi, Yu and Yang, Baosong and others},
  journal={arXiv preprint arXiv:2601.21337},
  year={2026}
}

@inproceedings{dang2026polyglotlion,
  title={{Polyglot-Lion}: Efficient Multilingual {ASR} for {Singapore} via Balanced Fine-Tuning of {Qwen3-ASR}},
  author={Dang, Quy-Anh and Ngo, Chris},
  booktitle={Proceedings of the 1st Workshop on Multilinguality in the Era of Large Language Models (MeLLM 2026)},
  pages={191--200},
  year={2026}
}

@inproceedings{koh2019nsc,
  title={Building the {Singapore} {English} {National} {Speech} {Corpus}},
  author={Koh, Jia Xin and Mislan, Aqilah and Khoo, Kevin and Ang, Brian and Ang, Wilson and Ng, Charmaine and Tan, Ying-Ying},
  booktitle={Proc. Interspeech 2019},
  pages={321--325},
  year={2019}
}

@inproceedings{hofbauer2008atcosim,
  title={{The ATCOSIM Corpus of Non-Prompted Clean Air Traffic Control Speech.}},
  author={Hofbauer, Konrad and Petrik, Stefan and Hering, Horst},
  booktitle={LREC},
  volume={3},
  number={5},
  pages={8},
  year={2008}
}

@article{hu2024star,
  title={Self-taught recognizer: Toward unsupervised adaptation for speech foundation models},
  author={Hu, Yuchen and Chen, Chen and Yang, Chao-Han H and Qin, Chengwei and Chen, Pin-Yu and Chng, Eng S and Zhang, Chao},
  journal={Advances in Neural Information Processing Systems},
  volume={37},
  pages={29566--29594},
  year={2024}
}

@article{park2020noisystudent,
  title={Improved noisy student training for automatic speech recognition},
  author={Park, Daniel S and Zhang, Yu and Jia, Ye and Han, Wei and Chiu, Chung-Cheng and Li, Bo and Wu, Yonghui and Le, Quoc V},
  journal={arXiv preprint arXiv:2005.09629},
  year={2020}
}

@inproceedings{kahn2020selftraining,
  title={Self-training for end-to-end speech recognition},
  author={Kahn, Jacob and Lee, Ann and Hannun, Awni},
  booktitle={ICASSP 2020-2020 IEEE International Conference on Acoustics, Speech and Signal Processing (ICASSP)},
  pages={7084--7088},
  year={2020},
  organization={IEEE}
}

@article{xu2020ipl,
  title={Iterative pseudo-labeling for speech recognition},
  author={Xu, Qiantong and Likhomanenko, Tatiana and Kahn, Jacob and Hannun, Awni and Synnaeve, Gabriel and Collobert, Ronan},
  journal={arXiv preprint arXiv:2005.09267},
  year={2020}
}

@article{likhomanenko2021slimipl,
  title={slimipl: Language-model-free iterative pseudo-labeling},
  author={Likhomanenko, Tatiana and Xu, Qiantong and Kahn, Jacob and Synnaeve, Gabriel and Collobert, Ronan},
  journal={arXiv preprint arXiv:2010.11524},
  year={2020}
}

@inproceedings{khurana2021dust,
  title={Unsupervised domain adaptation for speech recognition via uncertainty driven self-training},
  author={Khurana, Sameer and Moritz, Niko and Hori, Takaaki and Le Roux, Jonathan},
  booktitle={ICASSP 2021-2021 IEEE International Conference on Acoustics, Speech and Signal Processing (ICASSP)},
  pages={6553--6557},
  year={2021},
  organization={IEEE}
}

@article{lin2022suta,
  title={Listen, adapt, better wer: Source-free single-utterance test-time adaptation for automatic speech recognition},
  author={Lin, Guan-Ting and Li, Shang-Wen and Lee, Hung-yi},
  journal={arXiv preprint arXiv:2203.14222},
  year={2022}
}

@inproceedings{peyser2020propernoun,
  title={Improving proper noun recognition in end-to-end asr by customization of the mwer loss criterion},
  author={Peyser, Cal and Sainath, Tara N and Pundak, Golan},
  booktitle={ICASSP 2020-2020 IEEE international conference on acoustics, speech and signal processing (ICASSP)},
  pages={7789--7793},
  year={2020},
  organization={IEEE}
}

@article{speer2022wordfreq,
  title={rspeer/wordfreq: v3. 0},
  author={Speer, Robyn},
  journal={Zenodo},
  year={2022}
}

@article{bernard2021phonemizer,
  title={Phonemizer: Text to phones transcription for multiple languages in python},
  author={Bernard, Mathieu and Titeux, Hadrien},
  journal={Journal of Open Source Software},
  volume={6},
  number={68},
  pages={3958},
  year={2021}
}

@misc{openflights,
  author       = {{OpenFlights}},
  title        = {Airport, Airline and Route Data},
  howpublished = {\url{https://openflights.org/data}},
  note         = {Accessed 2026-11},
  year         = {2026}
}

@misc{ourairports,
  author       = {{OurAirports}},
  title        = {Open Data Downloads},
  howpublished = {\url{https://ourairports.com/data/}},
  note         = {Public domain; accessed 2026-11},
  year         = {2026}
}

@inproceedings{librispeech,
  title={Librispeech: an asr corpus based on public domain audio books},
  author={Panayotov, Vassil and Chen, Guoguo and Povey, Daniel and Khudanpur, Sanjeev},
  booktitle={2015 IEEE international conference on acoustics, speech and signal processing (ICASSP)},
  pages={5206--5210},
  year={2015},
  organization={IEEE}
}

@inproceedings{commonvoice,
  title={Common voice: A massively-multilingual speech corpus},
  author={Ardila, Rosana and Branson, Megan and Davis, Kelly and Kohler, Michael and Meyer, Josh and Henretty, Michael and Morais, Reuben and Saunders, Lindsay and Tyers, Francis and Weber, Gregor},
  booktitle={Proceedings of the twelfth language resources and evaluation conference},
  pages={4218--4222},
  year={2020}
}

@inproceedings{voxpopuli,
  title={VoxPopuli: A large-scale multilingual speech corpus for representation learning, semi-supervised learning and interpretation},
  author={Wang, Changhan and Riviere, Morgane and Lee, Ann and Wu, Anne and Talnikar, Chaitanya and Haziza, Daniel and Williamson, Mary and Pino, Juan and Dupoux, Emmanuel},
  booktitle={Proceedings of the 59th Annual Meeting of the Association for Computational Linguistics and the 11th International Joint Conference on Natural Language Processing (Volume 1: Long Papers)},
  pages={993--1003},
  year={2021}
}

@article{wang2026evoaudio,
  title={EvoAudio: Recursive self-improvement for audio understanding},
  author={Wang, Yuxiang and Cai, Shengbo and Shen, Yingda and Hsu, Ming-Hao and Ni, Qinke and Zhang, Liqiang and Sun, Teddy and Yevs, Steve and Wu, Zhizheng},
  journal={arXiv preprint arXiv:2609.27389},
  year={2026}
}

@inproceedings{zhang2024personalisation,
  title={Consistency Based Unsupervised Self-Training for ASR Personalisation},
  author={Zhang, Jisi and Rajan, Vandana and Mehmood, Haaris and Tuckey, David and Parada, Pablo Peso and Jalal, Md Asif and Saravanan, Karthikeyan and Lee, Gil Ho and Lee, Jungin and Jung, Seokyeong},
  booktitle={2023 IEEE Automatic Speech Recognition and Understanding Workshop (ASRU)},
  pages={1--8},
  year={2023},
  organization={IEEE}
}

@article{fan2026audiorsi,
  title={AudioRSI: Recursively Self-Improving Audio Reasoners},
  author={Fan, Jiajun and Ren, Roger and Li, Jingyuan and Pandey, Rahul and Shivakumar, Prashanth Gurunath and Gandhe, Ankur and Gu, Yile and Liu, Ge and Bulyko, Ivan},
  journal={arXiv preprint arXiv:2610.36578},
  year={2026}
}

\end{document}